\documentclass[aps,prl,twocolumn,superscriptaddress,floatfix]{revtex4-2}
\usepackage{amsmath,amssymb,graphicx,xcolor}
\usepackage[colorlinks=true,allcolors=blue]{hyperref}
\newcommand{\T}{\mathcal{T}}
\newcommand{\Rr}{\mathcal{R}}
\newcommand{\al}{\mathrm{alt}}
\newcommand{\di}{\mathrm{di}}
\newcommand{\en}{\mathrm{ends}}
\newcommand{\cen}{\mathrm{center}}

\begin{document}

\title{Local-Environment Rouse Model for Copolymer Relaxation}

\author{Zhenghao Wu}
\email{zhenghao.wu@xjtlu.edu.cn}
\affiliation{Academy of Life and Natural Sciences, Xi'an Jiaotong-Liverpool University, Suzhou 215123, Jiangsu, P. R. China}

\date{December 31, 2026}

\begin{abstract}
The Rouse model describes copolymers by giving each type of monomer its own friction. We simulate bead-spring melts in which the sequence changes the dynamics but not the structure, and show by an exact relation that no choice of these frictions fits all sequences. Slow neighbors along the chain raise the friction of fast monomers severalfold. We develop a local-environment Rouse (LER) model in which segmental friction depends on the local molecular environment, not on monomer identity alone. Calibrated on four short chains, it predicts the relaxation times of new sequences and threefold longer chains with errors of 5--8\%.
\end{abstract}

\maketitle

The Rouse model describes an unentangled polymer as a chain of beads connected by springs, with a friction coefficient assigned to each bead~\cite{Rouse1953,Doi1986}. An extension developed for block copolymers assigns one friction coefficient to each monomer type~\cite{Hansen1975,Hall1975,Stockmayer1975,Wang1975}. This description implicitly assumes that each monomer retains its friction coefficient when the sequence changes. Sequence-controlled synthesis~\cite{Lutz2013} gives this assumption practical weight, because it allows the dynamics of one sequence to be predicted from that of another.

Several observations call this assumption into question. In miscible blends, the friction of each component depends on its local environment~\cite{Lodge2000,Brodeck2010,ArreseIgor2011}. In disordered styrene--isoprene tetrablock copolymers, the two monomer types have nearly identical friction coefficients at a given composition~\cite{Chapman1998,Milhaupt1998}. Monomer sequence shifts the glass transition of model copolymers~\cite{Drayer2022}, and theories of copolymer liquids link sequence to viscosity through structure and concentration fluctuations~\cite{Kumaran1996,Shi2023}. In these systems, however, packing and interactions change together with the friction, and refitting the friction coefficients can obscure discrepancies with the Rouse model. Previous tests of the Rouse model examined the shape of mode relaxation functions~\cite{Phillies2023} and the mobility of identical monomers along a chain~\cite{Diddens2015}. Heterogeneous Rouse models relate chain dynamics to averages over a distribution of segmental mobilities~\cite{Niedzwiedz2007,Hung2018,Yue2025}. Here we ask what determines these mobilities. Does a monomer retain its friction when its neighbors are rearranged at fixed equilibrium structure? If it does, a single pair of friction coefficients must describe all sequences of a binary copolymer.

In this Letter, we study bead-spring melts in which rearranging the sequence changes the dynamics but not the equilibrium structure. The naive Rouse model misidentifies the slowest sequence. We derive an exact relation among the relaxation times of four sequences, from which the friction coefficients drop out, and use it to show that no single pair of coefficients describes all four. We then extract bead-specific frictions directly from the melt dynamics and show that slow monomers increase the friction of their fast neighbors. We incorporate this effect into a local-environment Rouse (LER) model, in which the friction of a segment depends on its neighbors along the chain as well as on its type, and test it on new sequences and longer chains.

\begin{figure*}
\includegraphics{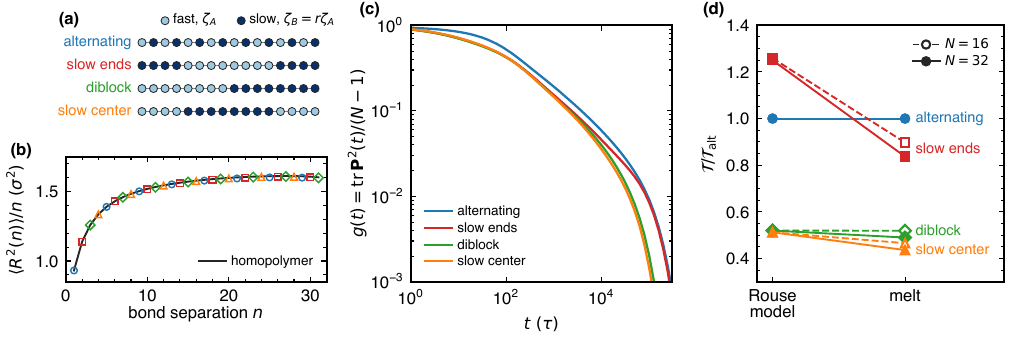}
\caption{Identical equilibrium structure and distinct dynamics. (a) Four sequences at $N=16$. Fast and slow beads have identical interactions. (b) Mean-square internal distance divided by the bond separation $n$ for $N=32$ and $r=100$. Each sequence is plotted at every fourth value of $n$, with symbols as in (d). (c) Bond-vector relaxation function $g(t)=\mathrm{tr}\,\mathbf{P}^2(t)/(N-1)$, the normalized stress relaxation function of a Rouse chain, for the same melts. (d) Summed relaxation time $\T$ normalized by that of the alternating chain at $r=100$. The Rouse model, Eq.~(\ref{eq:T}) with ideal-chain conformations and nominal frictions, predicts slower relaxation for the chain with slow ends than for the alternating chain. The melts show the reverse ordering. Error bars are smaller than the symbols.}
\label{fig:dynamics}
\end{figure*}

\emph{Melts and the Rouse model.}---We simulate melts of 512 flexible Kremer--Grest chains~\cite{Kremer1988,Kremer1990} with $N=16$, 32, or 48 beads per chain at a number density of $0.85\,\sigma^{-3}$ and $k_BT=\epsilon$. Each chain contains equal numbers of fast ($A$) and slow ($B$) beads. The two types differ in their Langevin thermostat friction coefficients, $\zeta_A=10\,m/\tau$ and $\zeta_B=r\zeta_A$, with $r=10$ or 100. We study the four sequences in Fig.~\ref{fig:dynamics}(a) and two irregular sequences~\cite{SM}. The friction coefficients do not enter the equilibrium distribution, so all sequences have the same equilibrium structure. The measured mean-square internal distances agree across sequences to within 0.3\% for every bead pair [Fig.~\ref{fig:dynamics}(b)].

Let $\mathbf{R}_i$ denote the position of bead $i$ and $\mathbf{C}(t)$ the correlation matrix of the $N-1$ bond vectors. We define the normalized matrix $\mathbf{P}(t)=\mathbf{C}^{-1/2}(0)\,\mathbf{C}(t)\,\mathbf{C}^{-1/2}(0)$. The sum of the stress relaxation times $\tau_p$, $\T=\sum_p\tau_p=\tfrac12\int_0^\infty\mathrm{tr}\,\mathbf{P}(t)\,dt$, determines the chain contribution to the zero-shear viscosity in the Rouse model. We evaluate the integral directly from the measured correlations, without fitting a relaxation model. Uncertainties are the larger of a block-bootstrap estimate and the standard error over three independent replicas~\cite{SM}.

For a Rouse chain with linear restoring forces and bead friction coefficients $\zeta_i$, we obtain~\cite{SM}
\begin{equation}
\T=\frac{1}{6k_BT}\sum_{i<j}\frac{\zeta_i\zeta_j}{\sum_k\zeta_k}\,\big\langle|\mathbf{R}_i-\mathbf{R}_j|^2\big\rangle .
\label{eq:T}
\end{equation}
Each mean-square internal distance enters with a weight proportional to $\zeta_i\zeta_j/\sum_k\zeta_k$. The conformations enter only through these distances, which can be measured, so the chain need not be ideal. Bead inertia and bead-specific memory kernels $K_i(t)$ leave Eq.~(\ref{eq:T}) unchanged provided that $\int_0^\infty K_i(t)\,dt=\zeta_i$~\cite{SM}. The relation extends to melts. In equilibrium, the bond vectors obey an exact linear equation whose memory matrix incorporates anharmonic and interchain forces~\cite{Mori1965}. Equation~(\ref{eq:T}) holds whenever the zero-frequency limit of this matrix corresponds to independent friction on each bead.

The naive Rouse model, which uses the nominal friction coefficients, gives the wrong ordering of relaxation times [Fig.~\ref{fig:dynamics}(c,d)]. At $r=100$, Eq.~(\ref{eq:T}) for an ideal chain predicts that $\T$ is about 25\% larger for the chain with slow ends than for the alternating chain. In the melts, $\T$ is 10\% smaller at $N=16$ and 16\% smaller at $N=32$. The alternating chain is therefore the slowest of the four in the melt. At fixed chain length and composition, the Rouse model also predicts the same center-of-mass diffusion coefficient $D$ for all sequences. In the melts at $r=100$, $D$ exceeds that of the alternating chain by up to 58\% at $N=16$ and 69\% at $N=32$.

\emph{A test independent of friction coefficients.}---The effective frictions in a melt may differ from the nominal values. Could another pair of coefficients describe all four sequences? We call friction transferable if, at zero frequency, it acts independently on each bead and depends only on its type. Then $\zeta_i=\bar\zeta(1+\chi s_i)$, where $\bar\zeta=(\zeta_A+\zeta_B)/2$, $s_i=-1$ for $A$ and $+1$ for $B$, and $\chi=(\zeta_B-\zeta_A)/(\zeta_B+\zeta_A)<1$. For an ideal chain with spring constant $k$,
\begin{equation}
\T=\frac{\bar\zeta}{2kN}\left[\frac{N(N^2-1)}{6}+\chi P-\chi^2Q\right],
\label{eq:PQ}
\end{equation}
where $S_j=\sum_{i=1}^{j}s_i$, $P=\sum_{j=1}^{N-1}(N-2j)S_j$, and $Q=\sum_{j=1}^{N-1}S_j^2$. The quantity $P$ measures the tendency of slow beads to occupy the chain ends, and $Q$ measures the cumulative composition imbalance along the chain. For the alternating chain and the diblock, $P=0$. For the chains with slow ends and a slow center, $P$ has equal magnitude and opposite signs. Averaging the latter two times cancels the linear term in $\chi$. Eliminating the remaining dependence on friction gives
\begin{equation}
\tfrac12\left(\T_\en+\T_\cen\right)=(1-\beta)\,\T_\al+\beta\,\T_\di ,
\label{eq:rel}
\end{equation}
where $\beta=(N^2-16)/[4(N^2-4)]$. All friction coefficients have dropped out. For distinct friction coefficients, the differences between relaxation times also satisfy
\begin{equation}
\Rr\equiv\frac{\T_\al-\T_\di}{\T_\en-\T_\cen}=\frac23\left(1-\frac{4}{N^2}\right)\chi<\frac23 .
\label{eq:R}
\end{equation}
For nonideal conformations, the two relations retain their form, with $\Rr=C_N\chi<C_N$. We calculate $C_N$ and $\beta$ from the measured mean-square internal distances~\cite{SM}. A violation of Eq.~(\ref{eq:rel}) rules out every pair of transferable friction coefficients. This test leaves open heterogeneous Rouse models, in which monomers of the same type can have different mobilities~\cite{Hung2018,Yue2025}.

\begin{figure*}
\includegraphics{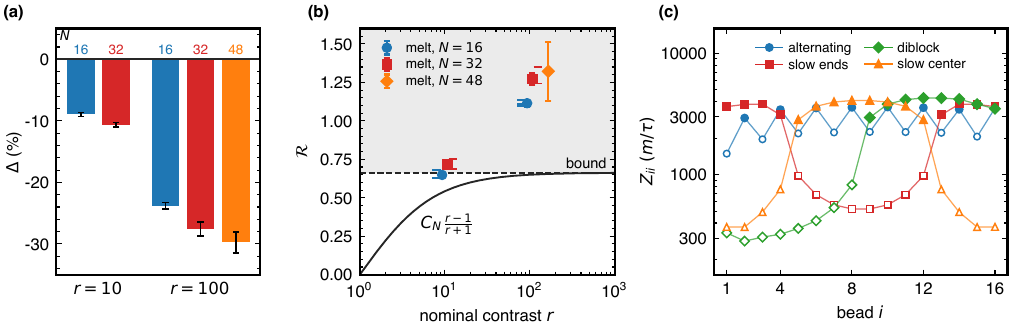}
\caption{Tests of friction transferability. (a) Relative deviation $\Delta$ of the left-hand side of Eq.~(\ref{eq:rel}) from the right-hand side. Transferable friction requires $\Delta=0$. (b) $\Rr$ as a function of the nominal friction ratio $r$. Short horizontal marks indicate individual replicas. The solid curve gives the prediction for the nominal frictions. The dashed line marks the upper bound for any pair of positive friction coefficients. Both use $C_N$ from the measured conformations at $N=32$. The value at $N=16$ is 2\% lower. (c) Friction of each bead: diagonal elements $Z_{ii}$ of the zero-frequency friction matrix extracted from trajectories at $N=16$ and $r=100$. Open and filled symbols denote fast and slow beads, respectively.}
\label{fig:violation}
\end{figure*}

We quantify the deviation from Eq.~(\ref{eq:rel}) by $\Delta=(\T_\en+\T_\cen)/[2(1-\beta)\T_\al+2\beta\T_\di]-1$. For $N=16$ and 32, respectively, $\Delta=-9.0(3)\%$ and $-10.6(4)\%$ at $r=10$, and $-23.8(5)\%$ and $-27.6(11)\%$ at $r=100$ [Fig.~\ref{fig:violation}(a)]. All four deviations exceed 20 standard errors, so transferable friction is excluded at both contrasts. At $r=100$, $\Rr=1.115(21)$ and $1.272(36)$, well above the respective bounds of 0.650 and 0.663 [Fig.~\ref{fig:violation}(b)]. Reproducing these values with transferable frictions would require a negative friction coefficient for the fast beads. At $r=10$, $\Rr=0.648(17)$ and $0.717(21)$, much closer to the bounds. Equation~(\ref{eq:rel}) is the more sensitive of the two tests and is robust to chain-end effects. When we allow friction to decrease near the ends as in the homopolymer, $\Rr$ can reach 0.69, yet Eq.~(\ref{eq:rel}) still holds to within 0.3\%~\cite{SM}.

Several controls confirm that the violation arises in the melt~\cite{SM}. Substituting Green--Kubo viscosities for $\T$ gives $\Rr=1.22(2)$ and $1.32(1)$ at $r=100$ for $N=16$ and 32, respectively. In $N=16$ melts without thermostat drag, $A$ and $B$ beads differ only in mass, by a factor of 100, and collisions generate all the friction. The violation persists, with $\Delta=-22.6(2)\%$ and $\Rr=1.78(3)$. Ideal chains subject to the same thermostat as the melts satisfy Eq.~(\ref{eq:rel}) within uncertainty, with $\Delta=0.4(10)\%$. Equation~(\ref{eq:T}) already accounts for memory effects acting on individual beads, which can be strong in dynamically asymmetric blends~\cite{Moreno2008}. The zero-frequency friction must therefore depend on the bead's environment, couple different beads, or both.

\emph{Origin of the sequence dependence.}---The bond correlations, the response of the center of mass to the bond vectors, and $D$ together determine the full zero-frequency friction matrix $\mathbf{Z}$ of a chain~\cite{SM}. This procedure requires no assumed friction model and complements methods for extracting site-specific friction directly from trajectories~\cite{Hall2025}. Independent bead frictions give a diagonal matrix. Transferability further restricts the diagonal to one value per monomer type. Figure~\ref{fig:violation}(c) shows $Z_{ii}$ in units of $m/\tau$ for $N=16$ and $r=100$. Across the four sequences, the mean $Z_{ii}$ for slow beads varies by 12\%. For fast beads, it increases nearly fivefold, from 423 in the diblock to 2079 in the alternating chain. In a melt of fast beads alone, the mean is 87. Most of the friction of a fast bead therefore comes from the slow beads around it. The mean number of slow beads from other chains within $1.5\,\sigma$ of a fast bead is 3.86 and varies by at most 0.2\% across sequences. The number of slow neighbors along the same chain, however, depends on sequence. In the diblock, $Z_{ii}$ nearly doubles from 418 to 824 over the last three fast beads approaching the junction. The magnitudes of the off-diagonal elements are at most 30\% of the geometric mean of the corresponding diagonal elements. Retaining only the diagonal gives $\Delta=-19.5\%$, compared with $-23.8\%$ for the full matrix~\cite{SM}, and $\Rr=0.95$, which is above the bound of 0.650. The environment-dependent friction of single beads thus accounts for most of the violation. The off-diagonal elements account for nearly all of the difference in $D$ between chains with slow ends and those with a slow center. Thus, diffusion and viscosity can yield different estimates of friction, as reported for coarse-grained melts~\cite{Johnson2023}.

\emph{Local-environment Rouse model.}---Guided by these results, we retain the Rouse chain and modify the friction assigned to each bead. In the LER model,
\begin{equation}
\zeta_i=\zeta_0\exp(\theta b_i+Jh_i),
\label{eq:nn}
\end{equation}
where $b_i=1$ for slow beads and 0 for fast beads. For a fast bead, $h_i$ counts its slow nearest neighbors along the chain. We set $h_i=0$ for slow beads, whose mean friction varies by only 12\% across sequences. Thus $\zeta_0$ is the friction of a fast bead with no slow nearest neighbors, and $e^\theta$ is the ratio of the slow-bead friction to $\zeta_0$. The similar interchain contact counts across sequences motivate this focus on bonded neighbors. Friction still acts independently on each bead, so Eq.~(\ref{eq:T}) applies, but it is no longer transferable. The springs already slow fast beads bonded to slow ones, an effect contained in Eq.~(\ref{eq:T}). The parameter $J$ describes the additional friction associated with each slow neighbor.

\begin{figure*}
\includegraphics{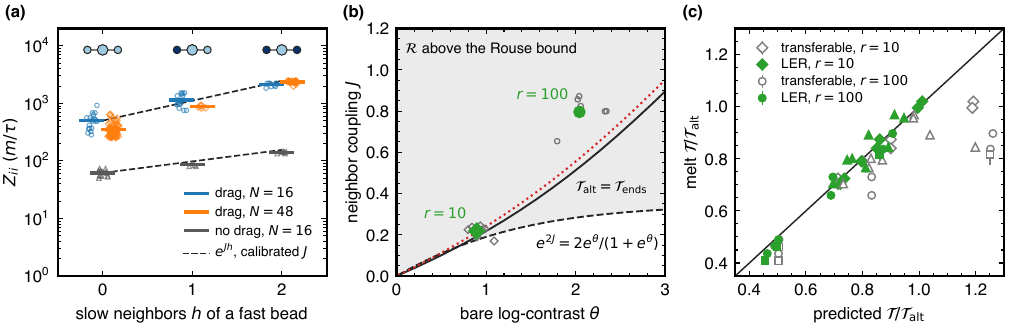}
\caption{Local-environment Rouse model. (a) Friction $Z_{ii}$ of interior fast beads with $h$ slow nearest neighbors along the chain, with thermostat drag ($r=100$) or without it (mass ratio 100). Bars indicate means. Dashed lines show the dependence $e^{Jh}$ with the calibrated $J$. Sketches show a fast bead and its neighbors. (b) Model predictions for $N\to\infty$. Equation~(\ref{eq:rel}) fails for all $J>0$. Above the dashed curve, $\Rr$ exceeds the Rouse bound. Above the solid curve, the alternating chain relaxes more slowly than the chain with slow ends. The dotted curve gives the latter boundary at $N=32$. Filled symbols show the calibrated parameters and small open symbols show alternative calibrations. (c) Measured versus predicted $\T/\T_\al$ for sequences outside the calibration set. Diamonds ($r=10$) and circles ($r=100$) show the tests at $N=16$ (slow ends and slow center) and $N=32$ (all sequences). Triangles and squares show predictions made before simulation for eight random 16-bead sequences and three 48-bead sequences, respectively, at $r=100$. Open symbols show transferable frictions with the same calibration.}
\label{fig:neighbor}
\end{figure*}

In an alternating chain, nearly every fast bead has $h=2$. In the block sequences, only fast beads at block junctions have $h>0$. Let $x=(e^\theta-1)/(e^\theta+1)$ and $y=(e^{2J}-1)/(e^\theta+1)$. In the long-chain limit, the relative deviation from Eq.~(\ref{eq:rel}) becomes~\cite{SM}
\begin{equation}
\Delta\to-\frac{3y/4}{1+3y/4-x^2/8} .
\label{eq:Rnn}
\end{equation}
Any $J>0$ gives $\Delta<0$, as observed in the melts. The ratio $\Rr$ exceeds the bound in Eq.~(\ref{eq:R}) when $e^{2J}>2e^\theta/(1+e^\theta)$. The alternating chain relaxes more slowly than the chain with slow ends when $e^{2J}-1>(e^\theta-1)(e^\theta+2)/[4(e^\theta+1)]$. Thus, the same mechanism explains both the violation of transferability and the reversal of the relaxation order [Fig.~\ref{fig:neighbor}(b)].

At each friction contrast, we determine $\theta$ and $J$ from the relaxation times and diffusion coefficients of four 16-bead sequences, namely the alternating chain, the diblock, and two irregular sequences~\cite{SM}. All quantities are taken relative to the alternating chain, so $\zeta_0$ cancels. We obtain $\theta=0.90$ and $J=0.22$ at $r=10$, and $\theta=2.04$ and $J=0.80$ at $r=100$. At the higher contrast, each slow neighbor increases the friction of a fast bead by a factor of $e^J=2.2$. The measured $Z_{ii}$, which were not used in the calibration, increase by factors of 1.8 to 2.7 per slow neighbor [Fig.~\ref{fig:neighbor}(a)]. For comparison, we calibrate a pair of transferable frictions on the same data with $J=0$.

\emph{Predictive tests.}---Without further adjustment, we predict $\T/\T_\al$ for the two remaining 16-bead sequences (slow ends and slow center) and for all sequences at $N=32$ [Fig.~\ref{fig:neighbor}(c)]. We report the root-mean-square error in $\ln(\T/\T_\al)$. For $N=32$, the LER errors are 0.015 at $r=10$ and 0.046 at $r=100$, compared with 0.086 and 0.226 for transferable frictions. The model predicts $\Delta=-10\%$ and $-24\%$, compared with $-10.6(4)\%$ and $-27.6(11)\%$ in the melts. At $r=10$, the calibrated parameters lie near the curve $\T_\al=\T_\en$, and the two relaxation times in the melt indeed agree to within 2\%.

We then fixed the model and its parameters and predicted $\T/\T_\al$ at $r=100$ for eight random 16-bead sequences and for the 48-bead diblock, slow-ends, and slow-center chains before simulating these melts~\cite{SM}. For the random sequences, the error is 0.054 with the LER model and 0.142 with transferable frictions. The improvement is greatest for the three sequences with the longest blocks, for which the respective errors are 0.068 and 0.226. In well-mixed chains, fast beads have similar environments, and both errors are about 0.04. At $N=48$, three times the chain length used for calibration, the melts give $\Delta=-30(2)\%$ and $\T_\en/\T_\al=0.82(4)$. The LER model predicts $-25\%$ and 0.86, whereas transferable frictions give 0 and 1.25. The respective errors in $\ln(\T/\T_\al)$ are 0.082 and 0.279. Across all tests, the LER model also reduces the error in $\ln(D/D_\al)$ by a factor of two to three~\cite{SM}.

The remaining deviations show what lies beyond the nearest neighbors. At $r=100$, the error rises from 0.046 at $N=32$ to 0.082 at $N=48$, and estimates of $J$ from individual sequences range from 0.57 to 0.95. Chains with a slow center diffuse 31--37\% faster than chains with slow ends, although the LER model predicts identical values~\cite{SM}. The influence of slow beads may extend beyond their nearest neighbors, and the friction couples different beads. Adding one parameter that couples adjacent beads reduces the relaxation-time error from 0.054 to 0.016 for the random sequences and from 0.068 to 0.045 for $N=48$, both with measured chain statistics, but most of the discrepancy in $D$ persists~\cite{SM}.

\emph{Discussion.}---The LER model retains the linear Rouse chain with one friction coefficient per bead. Monomer type and local environment jointly determine that coefficient. In blends and copolymers, variations in friction are often attributed to composition, packing, or shifts in the glass transition. Here, at fixed overall composition and equilibrium structure, the mean friction of fast beads at $r=100$ is nearly five times higher in the alternating chain than in the diblock. Environment-dependent friction also arises in other systems. Coarse-grained models use configuration-dependent friction to reproduce collective transport~\cite{Lyu2023} and the kinetics of conformational changes~\cite{Ge2024}. In a folding protein, pH alters friction memory through salt bridges~\cite{Dalton2024,Dalton2025}. In real copolymers, differences in packing and interactions will add to the sequence effect isolated here. Transient interchain contacts provide another source of sequence-dependent dynamics in biomolecular condensates~\cite{Muthukumar2026}.

By imposing the dynamic contrast through thermostat friction or bead mass, we isolate the effect of sequence in unentangled melts at a single density. Deriving $\theta$ and $J$ from microscopic interactions is the next step. Equation~(\ref{eq:rel}) offers an experimental test of transferability using four sequences of equal length and composition. The test requires only $\T$ or an observable proportional to it with the same proportionality constant for all four sequences. In disordered, unentangled melts well above the glass transition, the zero-shear viscosity is such an observable to a good approximation. If the four copolymers share nearly ideal conformations, $\beta$ follows from $N$ alone, and viscometry tests friction transferability without fitting either friction coefficient.

\begin{acknowledgments}
The author acknowledges computational resources provided by Xi'an Jiaotong-Liverpool University and support from the National Natural Science Foundation of China (22503069), the Research Development Fund (RDF-23-01-052), SURF project, and PGRS from XJTLU (FOSA2406012). ChatGPT was used for polishing the language.
\end{acknowledgments}

\emph{Data availability.}---The LER package, including the melt data and simulation code, is available at \url{https://github.com/Chenghao-Wu/LocalEnvironmentRouseModel}.

\bibliography{refs}

\begin{thebibliography}{35}%
\makeatletter
\providecommand \@ifxundefined [1]{%
 \@ifx{#1\undefined}
}%
\providecommand \@ifnum [1]{%
 \ifnum #1\expandafter \@firstoftwo
 \else \expandafter \@secondoftwo
 \fi
}%
\providecommand \@ifx [1]{%
 \ifx #1\expandafter \@firstoftwo
 \else \expandafter \@secondoftwo
 \fi
}%
\providecommand \natexlab [1]{#1}%
\providecommand \enquote  [1]{``#1''}%
\providecommand \bibnamefont  [1]{#1}%
\providecommand \bibfnamefont [1]{#1}%
\providecommand \citenamefont [1]{#1}%
\providecommand \href@noop [0]{\@secondoftwo}%
\providecommand \href [0]{\begingroup \@sanitize@url \@href}%
\providecommand \@href[1]{\@@startlink{#1}\@@href}%
\providecommand \@@href[1]{\endgroup#1\@@endlink}%
\providecommand \@sanitize@url [0]{\catcode `\\12\catcode `\$12\catcode
  `\&12\catcode `\#12\catcode `\^12\catcode `\_12\catcode `\%12\relax}%
\providecommand \@@startlink[1]{}%
\providecommand \@@endlink[0]{}%
\providecommand \url  [0]{\begingroup\@sanitize@url \@url }%
\providecommand \@url [1]{\endgroup\@href {#1}{\urlprefix }}%
\providecommand \urlprefix  [0]{URL }%
\providecommand \Eprint [0]{\href }%
\providecommand \doibase [0]{https://doi.org/}%
\providecommand \selectlanguage [0]{\@gobble}%
\providecommand \bibinfo  [0]{\@secondoftwo}%
\providecommand \bibfield  [0]{\@secondoftwo}%
\providecommand \translation [1]{[#1]}%
\providecommand \BibitemOpen [0]{}%
\providecommand \bibitemStop [0]{}%
\providecommand \bibitemNoStop [0]{.\EOS\space}%
\providecommand \EOS [0]{\spacefactor3000\relax}%
\providecommand \BibitemShut  [1]{\csname bibitem#1\endcsname}%
\let\auto@bib@innerbib\@empty
\bibitem [{\citenamefont {Rouse}(1953)}]{Rouse1953}%
  \BibitemOpen
  \bibfield  {author} {\bibinfo {author} {\bibfnamefont {P.~E.}\ \bibnamefont
  {Rouse}},\ }\bibfield  {title} {\bibinfo {title} {{A Theory of the Linear
  Viscoelastic Properties of Dilute Solutions of Coiling Polymers}},\ }\href
  {https://doi.org/10.1063/1.1699180} {\bibfield  {journal} {\bibinfo
  {journal} {J. Chem. Phys.}\ }\textbf {\bibinfo {volume} {21}},\ \bibinfo
  {pages} {1272} (\bibinfo {year} {1953})}\BibitemShut {NoStop}%
\bibitem [{\citenamefont {Doi}\ and\ \citenamefont {Edwards}(1986)}]{Doi1986}%
  \BibitemOpen
  \bibfield  {author} {\bibinfo {author} {\bibfnamefont {M.}~\bibnamefont
  {Doi}}\ and\ \bibinfo {author} {\bibfnamefont {S.~F.}\ \bibnamefont
  {Edwards}},\ }\href@noop {} {\emph {\bibinfo {title} {The Theory of Polymer
  Dynamics}}}\ (\bibinfo  {publisher} {Clarendon Press},\ \bibinfo {address}
  {Oxford},\ \bibinfo {year} {1986})\BibitemShut {NoStop}%
\bibitem [{\citenamefont {Hansen}\ and\ \citenamefont
  {Shen}(1975)}]{Hansen1975}%
  \BibitemOpen
  \bibfield  {author} {\bibinfo {author} {\bibfnamefont {D.~R.}\ \bibnamefont
  {Hansen}}\ and\ \bibinfo {author} {\bibfnamefont {M.}~\bibnamefont {Shen}},\
  }\bibfield  {title} {\bibinfo {title} {{Viscoelastic Retardation Time
  Computations for Homogeneous Block Copolymers}},\ }\href
  {https://doi.org/10.1021/ma60045a020} {\bibfield  {journal} {\bibinfo
  {journal} {Macromolecules}\ }\textbf {\bibinfo {volume} {8}},\ \bibinfo
  {pages} {343} (\bibinfo {year} {1975})}\BibitemShut {NoStop}%
\bibitem [{\citenamefont {Hall}\ and\ \citenamefont
  {De~Wames}(1975)}]{Hall1975}%
  \BibitemOpen
  \bibfield  {author} {\bibinfo {author} {\bibfnamefont {W.~F.}\ \bibnamefont
  {Hall}}\ and\ \bibinfo {author} {\bibfnamefont {R.~E.}\ \bibnamefont
  {De~Wames}},\ }\bibfield  {title} {\bibinfo {title} {{Analytical Relations
  for Block Copolymer Relaxation Times in the Rouse Model}},\ }\href
  {https://doi.org/10.1021/ma60045a021} {\bibfield  {journal} {\bibinfo
  {journal} {Macromolecules}\ }\textbf {\bibinfo {volume} {8}},\ \bibinfo
  {pages} {349} (\bibinfo {year} {1975})}\BibitemShut {NoStop}%
\bibitem [{\citenamefont {Stockmayer}\ and\ \citenamefont
  {Kennedy}(1975)}]{Stockmayer1975}%
  \BibitemOpen
  \bibfield  {author} {\bibinfo {author} {\bibfnamefont {W.~H.}\ \bibnamefont
  {Stockmayer}}\ and\ \bibinfo {author} {\bibfnamefont {J.~W.}\ \bibnamefont
  {Kennedy}},\ }\bibfield  {title} {\bibinfo {title} {{Viscoelastic Spectrum of
  Free-Draining Block Copolymers}},\ }\href
  {https://doi.org/10.1021/ma60045a022} {\bibfield  {journal} {\bibinfo
  {journal} {Macromolecules}\ }\textbf {\bibinfo {volume} {8}},\ \bibinfo
  {pages} {351} (\bibinfo {year} {1975})}\BibitemShut {NoStop}%
\bibitem [{\citenamefont {Wang}\ and\ \citenamefont
  {DiMarzio}(1975)}]{Wang1975}%
  \BibitemOpen
  \bibfield  {author} {\bibinfo {author} {\bibfnamefont {F.~W.}\ \bibnamefont
  {Wang}}\ and\ \bibinfo {author} {\bibfnamefont {E.~A.}\ \bibnamefont
  {DiMarzio}},\ }\bibfield  {title} {\bibinfo {title} {{The Dynamics of
  Block-Copolymer Molecules in Solution. The Free-Draining Limit}},\ }\href
  {https://doi.org/10.1021/ma60045a023} {\bibfield  {journal} {\bibinfo
  {journal} {Macromolecules}\ }\textbf {\bibinfo {volume} {8}},\ \bibinfo
  {pages} {356} (\bibinfo {year} {1975})}\BibitemShut {NoStop}%
\bibitem [{\citenamefont {Lutz}\ \emph {et~al.}(2013)\citenamefont {Lutz},
  \citenamefont {Ouchi}, \citenamefont {Liu},\ and\ \citenamefont
  {Sawamoto}}]{Lutz2013}%
  \BibitemOpen
  \bibfield  {author} {\bibinfo {author} {\bibfnamefont {J.-F.}\ \bibnamefont
  {Lutz}}, \bibinfo {author} {\bibfnamefont {M.}~\bibnamefont {Ouchi}},
  \bibinfo {author} {\bibfnamefont {D.~R.}\ \bibnamefont {Liu}},\ and\ \bibinfo
  {author} {\bibfnamefont {M.}~\bibnamefont {Sawamoto}},\ }\bibfield  {title}
  {\bibinfo {title} {{Sequence-Controlled Polymers}},\ }\href
  {https://doi.org/10.1126/science.1238149} {\bibfield  {journal} {\bibinfo
  {journal} {Science}\ }\textbf {\bibinfo {volume} {341}},\ \bibinfo {pages}
  {1238149} (\bibinfo {year} {2013})}\BibitemShut {NoStop}%
\bibitem [{\citenamefont {Lodge}\ and\ \citenamefont
  {McLeish}(2000)}]{Lodge2000}%
  \BibitemOpen
  \bibfield  {author} {\bibinfo {author} {\bibfnamefont {T.~P.}\ \bibnamefont
  {Lodge}}\ and\ \bibinfo {author} {\bibfnamefont {T.~C.~B.}\ \bibnamefont
  {McLeish}},\ }\bibfield  {title} {\bibinfo {title} {{Self-Concentrations and
  Effective Glass Transition Temperatures in Polymer Blends}},\ }\href
  {https://doi.org/10.1021/ma9921706} {\bibfield  {journal} {\bibinfo
  {journal} {Macromolecules}\ }\textbf {\bibinfo {volume} {33}},\ \bibinfo
  {pages} {5278} (\bibinfo {year} {2000})}\BibitemShut {NoStop}%
\bibitem [{\citenamefont {Brodeck}\ \emph {et~al.}(2010)\citenamefont
  {Brodeck}, \citenamefont {Alvarez}, \citenamefont {Moreno}, \citenamefont
  {Colmenero},\ and\ \citenamefont {Richter}}]{Brodeck2010}%
  \BibitemOpen
  \bibfield  {author} {\bibinfo {author} {\bibfnamefont {M.}~\bibnamefont
  {Brodeck}}, \bibinfo {author} {\bibfnamefont {F.}~\bibnamefont {Alvarez}},
  \bibinfo {author} {\bibfnamefont {A.~J.}\ \bibnamefont {Moreno}}, \bibinfo
  {author} {\bibfnamefont {J.}~\bibnamefont {Colmenero}},\ and\ \bibinfo
  {author} {\bibfnamefont {D.}~\bibnamefont {Richter}},\ }\bibfield  {title}
  {\bibinfo {title} {{Chain Motion in Nonentangled Dynamically Asymmetric
  Polymer Blends: Comparison between Atomistic Simulations of PEO/PMMA and a
  Generic Bead--Spring Model}},\ }\href {https://doi.org/10.1021/ma902820a}
  {\bibfield  {journal} {\bibinfo  {journal} {Macromolecules}\ }\textbf
  {\bibinfo {volume} {43}},\ \bibinfo {pages} {3036} (\bibinfo {year}
  {2010})}\BibitemShut {NoStop}%
\bibitem [{\citenamefont {Arrese-Igor}\ \emph {et~al.}(2011)\citenamefont
  {Arrese-Igor}, \citenamefont {Alegría}, \citenamefont {Moreno},\ and\
  \citenamefont {Colmenero}}]{ArreseIgor2011}%
  \BibitemOpen
  \bibfield  {author} {\bibinfo {author} {\bibfnamefont {S.}~\bibnamefont
  {Arrese-Igor}}, \bibinfo {author} {\bibfnamefont {A.}~\bibnamefont
  {Alegría}}, \bibinfo {author} {\bibfnamefont {A.~J.}\ \bibnamefont
  {Moreno}},\ and\ \bibinfo {author} {\bibfnamefont {J.}~\bibnamefont
  {Colmenero}},\ }\bibfield  {title} {\bibinfo {title} {{Effect of Blending on
  the Chain Dynamics of the ``Low-$T_g$'' Component in Nonentangled and
  Dynamically Asymmetric Polymer Blends}},\ }\href
  {https://doi.org/10.1021/ma2000064} {\bibfield  {journal} {\bibinfo
  {journal} {Macromolecules}\ }\textbf {\bibinfo {volume} {44}},\ \bibinfo
  {pages} {3611} (\bibinfo {year} {2011})}\BibitemShut {NoStop}%
\bibitem [{\citenamefont {Chapman}\ \emph {et~al.}(1998)\citenamefont
  {Chapman}, \citenamefont {Hamersky}, \citenamefont {Milhaupt}, \citenamefont
  {Kostelecky}, \citenamefont {Lodge}, \citenamefont {von Meerwall},\ and\
  \citenamefont {Smith}}]{Chapman1998}%
  \BibitemOpen
  \bibfield  {author} {\bibinfo {author} {\bibfnamefont {B.~R.}\ \bibnamefont
  {Chapman}}, \bibinfo {author} {\bibfnamefont {M.~W.}\ \bibnamefont
  {Hamersky}}, \bibinfo {author} {\bibfnamefont {J.~M.}\ \bibnamefont
  {Milhaupt}}, \bibinfo {author} {\bibfnamefont {C.}~\bibnamefont
  {Kostelecky}}, \bibinfo {author} {\bibfnamefont {T.~P.}\ \bibnamefont
  {Lodge}}, \bibinfo {author} {\bibfnamefont {E.~D.}\ \bibnamefont {von
  Meerwall}},\ and\ \bibinfo {author} {\bibfnamefont {S.~D.}\ \bibnamefont
  {Smith}},\ }\bibfield  {title} {\bibinfo {title} {{Structure and Dynamics of
  Disordered Tetrablock Copolymers: Composition and Temperature Dependence of
  Local Friction}},\ }\href {https://doi.org/10.1021/ma971797q} {\bibfield
  {journal} {\bibinfo  {journal} {Macromolecules}\ }\textbf {\bibinfo {volume}
  {31}},\ \bibinfo {pages} {4562} (\bibinfo {year} {1998})}\BibitemShut
  {NoStop}%
\bibitem [{\citenamefont {Milhaupt}\ \emph {et~al.}(1998)\citenamefont
  {Milhaupt}, \citenamefont {Chapman}, \citenamefont {Lodge},\ and\
  \citenamefont {Smith}}]{Milhaupt1998}%
  \BibitemOpen
  \bibfield  {author} {\bibinfo {author} {\bibfnamefont {J.~M.}\ \bibnamefont
  {Milhaupt}}, \bibinfo {author} {\bibfnamefont {B.~R.}\ \bibnamefont
  {Chapman}}, \bibinfo {author} {\bibfnamefont {T.~P.}\ \bibnamefont {Lodge}},\
  and\ \bibinfo {author} {\bibfnamefont {S.~D.}\ \bibnamefont {Smith}},\
  }\bibfield  {title} {\bibinfo {title} {{Styrene and isoprene friction factors
  in styrene-isoprene matrices}},\ }\href
  {https://doi.org/10.1002/(sici)1099-0488(199812)36:17<3079::aid-polb8>3.0.co;2-6}
  {\bibfield  {journal} {\bibinfo  {journal} {J. Polym. Sci., Part B: Polym.
  Phys.}\ }\textbf {\bibinfo {volume} {36}},\ \bibinfo {pages} {3079} (\bibinfo
  {year} {1998})}\BibitemShut {NoStop}%
\bibitem [{\citenamefont {Drayer}\ and\ \citenamefont
  {Simmons}(2022)}]{Drayer2022}%
  \BibitemOpen
  \bibfield  {author} {\bibinfo {author} {\bibfnamefont {W.~F.}\ \bibnamefont
  {Drayer}}\ and\ \bibinfo {author} {\bibfnamefont {D.~S.}\ \bibnamefont
  {Simmons}},\ }\bibfield  {title} {\bibinfo {title} {{Sequence Effects on the
  Glass Transition of a Model Copolymer System}},\ }\href
  {https://doi.org/10.1021/acs.macromol.2c00664} {\bibfield  {journal}
  {\bibinfo  {journal} {Macromolecules}\ }\textbf {\bibinfo {volume} {55}},\
  \bibinfo {pages} {5926} (\bibinfo {year} {2022})}\BibitemShut {NoStop}%
\bibitem [{\citenamefont {Kumaran}(1996)}]{Kumaran1996}%
  \BibitemOpen
  \bibfield  {author} {\bibinfo {author} {\bibfnamefont {V.}~\bibnamefont
  {Kumaran}},\ }\bibfield  {title} {\bibinfo {title} {{Effect of dynamical
  asymmetry on the viscosity of a random copolymer melt}},\ }\href
  {https://doi.org/10.1063/1.471077} {\bibfield  {journal} {\bibinfo  {journal}
  {J. Chem. Phys.}\ }\textbf {\bibinfo {volume} {104}},\ \bibinfo {pages}
  {3120} (\bibinfo {year} {1996})}\BibitemShut {NoStop}%
\bibitem [{\citenamefont {Shi}\ and\ \citenamefont
  {Schweizer}(2023)}]{Shi2023}%
  \BibitemOpen
  \bibfield  {author} {\bibinfo {author} {\bibfnamefont {G.}~\bibnamefont
  {Shi}}\ and\ \bibinfo {author} {\bibfnamefont {K.~S.}\ \bibnamefont
  {Schweizer}},\ }\bibfield  {title} {\bibinfo {title} {{Theory of the
  center-of-mass diffusion and viscosity of microstructured and variable
  sequence copolymer liquids}},\ }\href {https://doi.org/10.1039/d3sm01193c}
  {\bibfield  {journal} {\bibinfo  {journal} {Soft Matter}\ }\textbf {\bibinfo
  {volume} {19}},\ \bibinfo {pages} {8893} (\bibinfo {year}
  {2023})}\BibitemShut {NoStop}%
\bibitem [{\citenamefont {Phillies}(2023)}]{Phillies2023}%
  \BibitemOpen
  \bibfield  {author} {\bibinfo {author} {\bibfnamefont {G.~D.~J.}\
  \bibnamefont {Phillies}},\ }\bibfield  {title} {\bibinfo {title}
  {{Simulational Tests of the Rouse Model}},\ }\href
  {https://doi.org/10.3390/polym15122615} {\bibfield  {journal} {\bibinfo
  {journal} {Polymers}\ }\textbf {\bibinfo {volume} {15}},\ \bibinfo {pages}
  {2615} (\bibinfo {year} {2023})}\BibitemShut {NoStop}%
\bibitem [{\citenamefont {Diddens}\ and\ \citenamefont
  {Heuer}(2015)}]{Diddens2015}%
  \BibitemOpen
  \bibfield  {author} {\bibinfo {author} {\bibfnamefont {D.}~\bibnamefont
  {Diddens}}\ and\ \bibinfo {author} {\bibfnamefont {A.}~\bibnamefont
  {Heuer}},\ }\bibfield  {title} {\bibinfo {title} {{Chain end mobilities in
  polymer melts---A computational study}},\ }\href
  {https://doi.org/10.1063/1.4905238} {\bibfield  {journal} {\bibinfo
  {journal} {J. Chem. Phys.}\ }\textbf {\bibinfo {volume} {142}},\ \bibinfo
  {pages} {014906} (\bibinfo {year} {2015})}\BibitemShut {NoStop}%
\bibitem [{\citenamefont {Niedzwiedz}\ \emph {et~al.}(2007)\citenamefont
  {Niedzwiedz}, \citenamefont {Wischnewski}, \citenamefont {Monkenbusch},
  \citenamefont {Richter}, \citenamefont {Genix}, \citenamefont {Arbe},
  \citenamefont {Colmenero}, \citenamefont {Strauch},\ and\ \citenamefont
  {Straube}}]{Niedzwiedz2007}%
  \BibitemOpen
  \bibfield  {author} {\bibinfo {author} {\bibfnamefont {K.}~\bibnamefont
  {Niedzwiedz}}, \bibinfo {author} {\bibfnamefont {A.}~\bibnamefont
  {Wischnewski}}, \bibinfo {author} {\bibfnamefont {M.}~\bibnamefont
  {Monkenbusch}}, \bibinfo {author} {\bibfnamefont {D.}~\bibnamefont
  {Richter}}, \bibinfo {author} {\bibfnamefont {A.-C.}\ \bibnamefont {Genix}},
  \bibinfo {author} {\bibfnamefont {A.}~\bibnamefont {Arbe}}, \bibinfo {author}
  {\bibfnamefont {J.}~\bibnamefont {Colmenero}}, \bibinfo {author}
  {\bibfnamefont {M.}~\bibnamefont {Strauch}},\ and\ \bibinfo {author}
  {\bibfnamefont {E.}~\bibnamefont {Straube}},\ }\bibfield  {title} {\bibinfo
  {title} {{Polymer Chain Dynamics in a Random Environment: Heterogeneous
  Mobilities}},\ }\href {https://doi.org/10.1103/physrevlett.98.168301}
  {\bibfield  {journal} {\bibinfo  {journal} {Phys. Rev. Lett.}\ }\textbf
  {\bibinfo {volume} {98}},\ \bibinfo {pages} {168301} (\bibinfo {year}
  {2007})}\BibitemShut {NoStop}%
\bibitem [{\citenamefont {Hung}\ \emph {et~al.}(2018)\citenamefont {Hung},
  \citenamefont {Mangalara},\ and\ \citenamefont {Simmons}}]{Hung2018}%
  \BibitemOpen
  \bibfield  {author} {\bibinfo {author} {\bibfnamefont {J.-H.}\ \bibnamefont
  {Hung}}, \bibinfo {author} {\bibfnamefont {J.~H.}\ \bibnamefont
  {Mangalara}},\ and\ \bibinfo {author} {\bibfnamefont {D.~S.}\ \bibnamefont
  {Simmons}},\ }\bibfield  {title} {\bibinfo {title} {{Heterogeneous Rouse
  Model Predicts Polymer Chain Translational Normal Mode Decoupling}},\ }\href
  {https://doi.org/10.1021/acs.macromol.8b00135} {\bibfield  {journal}
  {\bibinfo  {journal} {Macromolecules}\ }\textbf {\bibinfo {volume} {51}},\
  \bibinfo {pages} {2887} (\bibinfo {year} {2018})}\BibitemShut {NoStop}%
\bibitem [{\citenamefont {Yue}\ and\ \citenamefont {Simmons}(2025)}]{Yue2025}%
  \BibitemOpen
  \bibfield  {author} {\bibinfo {author} {\bibfnamefont {P.}~\bibnamefont
  {Yue}}\ and\ \bibinfo {author} {\bibfnamefont {D.~S.}\ \bibnamefont
  {Simmons}},\ }\bibfield  {title} {\bibinfo {title} {{Quantitatively
  Connecting Experimental Time--Temperature--Superposition--Breakdown of
  Polymers near the Glass Transition to Dynamic Heterogeneity Via the
  Heterogeneous Rouse Model}},\ }\href
  {https://doi.org/10.1021/acs.macromol.4c00751} {\bibfield  {journal}
  {\bibinfo  {journal} {Macromolecules}\ }\textbf {\bibinfo {volume} {58}},\
  \bibinfo {pages} {109} (\bibinfo {year} {2025})}\BibitemShut {NoStop}%
\bibitem [{\citenamefont {Kremer}\ \emph {et~al.}(1988)\citenamefont {Kremer},
  \citenamefont {Grest},\ and\ \citenamefont {Carmesin}}]{Kremer1988}%
  \BibitemOpen
  \bibfield  {author} {\bibinfo {author} {\bibfnamefont {K.}~\bibnamefont
  {Kremer}}, \bibinfo {author} {\bibfnamefont {G.~S.}\ \bibnamefont {Grest}},\
  and\ \bibinfo {author} {\bibfnamefont {I.}~\bibnamefont {Carmesin}},\
  }\bibfield  {title} {\bibinfo {title} {{Crossover from Rouse to Reptation
  Dynamics: A Molecular-Dynamics Simulation}},\ }\href
  {https://doi.org/10.1103/physrevlett.61.566} {\bibfield  {journal} {\bibinfo
  {journal} {Phys. Rev. Lett.}\ }\textbf {\bibinfo {volume} {61}},\ \bibinfo
  {pages} {566} (\bibinfo {year} {1988})}\BibitemShut {NoStop}%
\bibitem [{\citenamefont {Kremer}\ and\ \citenamefont
  {Grest}(1990)}]{Kremer1990}%
  \BibitemOpen
  \bibfield  {author} {\bibinfo {author} {\bibfnamefont {K.}~\bibnamefont
  {Kremer}}\ and\ \bibinfo {author} {\bibfnamefont {G.~S.}\ \bibnamefont
  {Grest}},\ }\bibfield  {title} {\bibinfo {title} {{Dynamics of entangled
  linear polymer melts: A molecular-dynamics simulation}},\ }\href
  {https://doi.org/10.1063/1.458541} {\bibfield  {journal} {\bibinfo  {journal}
  {J. Chem. Phys.}\ }\textbf {\bibinfo {volume} {92}},\ \bibinfo {pages} {5057}
  (\bibinfo {year} {1990})}\BibitemShut {NoStop}%
\bibitem [{SM()}]{SM}%
  \BibitemOpen
  \href@noop {} {}\bibinfo {note} {See Supplemental Material for the derivation
  of Eqs.~(1)--(4) and (6), simulation and analysis details, validation tests,
  and tables of all results. It includes
  Refs.~\cite{Leimkuhler2013,Likhtman2007,Kalathi2014}.}\BibitemShut {Stop}%
\bibitem [{\citenamefont {Mori}(1965)}]{Mori1965}%
  \BibitemOpen
  \bibfield  {author} {\bibinfo {author} {\bibfnamefont {H.}~\bibnamefont
  {Mori}},\ }\bibfield  {title} {\bibinfo {title} {{Transport, Collective
  Motion, and Brownian Motion}},\ }\href {https://doi.org/10.1143/ptp.33.423}
  {\bibfield  {journal} {\bibinfo  {journal} {Prog. Theor. Phys.}\ }\textbf
  {\bibinfo {volume} {33}},\ \bibinfo {pages} {423} (\bibinfo {year}
  {1965})}\BibitemShut {NoStop}%
\bibitem [{\citenamefont {Moreno}\ and\ \citenamefont
  {Colmenero}(2008)}]{Moreno2008}%
  \BibitemOpen
  \bibfield  {author} {\bibinfo {author} {\bibfnamefont {A.~J.}\ \bibnamefont
  {Moreno}}\ and\ \bibinfo {author} {\bibfnamefont {J.}~\bibnamefont
  {Colmenero}},\ }\bibfield  {title} {\bibinfo {title} {{Entangledlike Chain
  Dynamics in Nonentangled Polymer Blends with Large Dynamic Asymmetry}},\
  }\href {https://doi.org/10.1103/physrevlett.100.126001} {\bibfield  {journal}
  {\bibinfo  {journal} {Phys. Rev. Lett.}\ }\textbf {\bibinfo {volume} {100}},\
  \bibinfo {pages} {126001} (\bibinfo {year} {2008})}\BibitemShut {NoStop}%
\bibitem [{\citenamefont {Hall}\ and\ \citenamefont {Guenza}(2025)}]{Hall2025}%
  \BibitemOpen
  \bibfield  {author} {\bibinfo {author} {\bibfnamefont {J.~M.}\ \bibnamefont
  {Hall}}\ and\ \bibinfo {author} {\bibfnamefont {M.~G.}\ \bibnamefont
  {Guenza}},\ }\bibfield  {title} {\bibinfo {title} {{Generalized Einstein
  Relation for Markovian Friction Coefficients from Molecular Trajectories}},\
  }\href {https://doi.org/10.1103/physrevlett.134.147101} {\bibfield  {journal}
  {\bibinfo  {journal} {Phys. Rev. Lett.}\ }\textbf {\bibinfo {volume} {134}},\
  \bibinfo {pages} {147101} (\bibinfo {year} {2025})}\BibitemShut {NoStop}%
\bibitem [{\citenamefont {Johnson}\ and\ \citenamefont
  {Phelan}(2023)}]{Johnson2023}%
  \BibitemOpen
  \bibfield  {author} {\bibinfo {author} {\bibfnamefont {L.~C.}\ \bibnamefont
  {Johnson}}\ and\ \bibinfo {author} {\bibfnamefont {F.~R.}\ \bibnamefont
  {Phelan}},\ }\bibfield  {title} {\bibinfo {title} {{Comparison of Friction
  Parametrization from Dynamics and Material Properties for a Coarse-Grained
  Polymer Melt}},\ }\href {https://doi.org/10.1021/acs.jpcb.3c03273} {\bibfield
   {journal} {\bibinfo  {journal} {J. Phys. Chem. B}\ }\textbf {\bibinfo
  {volume} {127}},\ \bibinfo {pages} {7054} (\bibinfo {year}
  {2023})}\BibitemShut {NoStop}%
\bibitem [{\citenamefont {Lyu}\ and\ \citenamefont {Lei}(2023)}]{Lyu2023}%
  \BibitemOpen
  \bibfield  {author} {\bibinfo {author} {\bibfnamefont {L.}~\bibnamefont
  {Lyu}}\ and\ \bibinfo {author} {\bibfnamefont {H.}~\bibnamefont {Lei}},\
  }\bibfield  {title} {\bibinfo {title} {{Construction of Coarse-Grained
  Molecular Dynamics with Many-Body Non-Markovian Memory}},\ }\href
  {https://doi.org/10.1103/physrevlett.131.177301} {\bibfield  {journal}
  {\bibinfo  {journal} {Phys. Rev. Lett.}\ }\textbf {\bibinfo {volume} {131}},\
  \bibinfo {pages} {177301} (\bibinfo {year} {2023})}\BibitemShut {NoStop}%
\bibitem [{\citenamefont {Ge}\ \emph {et~al.}(2024)\citenamefont {Ge},
  \citenamefont {Zhang},\ and\ \citenamefont {Lei}}]{Ge2024}%
  \BibitemOpen
  \bibfield  {author} {\bibinfo {author} {\bibfnamefont {P.}~\bibnamefont
  {Ge}}, \bibinfo {author} {\bibfnamefont {Z.}~\bibnamefont {Zhang}},\ and\
  \bibinfo {author} {\bibfnamefont {H.}~\bibnamefont {Lei}},\ }\bibfield
  {title} {\bibinfo {title} {{Data-Driven Learning of the Generalized Langevin
  Equation with State-Dependent Memory}},\ }\href
  {https://doi.org/10.1103/physrevlett.133.077301} {\bibfield  {journal}
  {\bibinfo  {journal} {Phys. Rev. Lett.}\ }\textbf {\bibinfo {volume} {133}},\
  \bibinfo {pages} {077301} (\bibinfo {year} {2024})}\BibitemShut {NoStop}%
\bibitem [{\citenamefont {Dalton}\ and\ \citenamefont
  {Netz}(2024)}]{Dalton2024}%
  \BibitemOpen
  \bibfield  {author} {\bibinfo {author} {\bibfnamefont {B.~A.}\ \bibnamefont
  {Dalton}}\ and\ \bibinfo {author} {\bibfnamefont {R.~R.}\ \bibnamefont
  {Netz}},\ }\bibfield  {title} {\bibinfo {title} {{pH Modulates Friction
  Memory Effects in Protein Folding}},\ }\href
  {https://doi.org/10.1103/physrevlett.133.188401} {\bibfield  {journal}
  {\bibinfo  {journal} {Phys. Rev. Lett.}\ }\textbf {\bibinfo {volume} {133}},\
  \bibinfo {pages} {188401} (\bibinfo {year} {2024})}\BibitemShut {NoStop}%
\bibitem [{\citenamefont {Dalton}\ \emph {et~al.}(2025)\citenamefont {Dalton},
  \citenamefont {Klimek}, \citenamefont {Kiefer}, \citenamefont {Br{\"u}nig},
  \citenamefont {Colinet}, \citenamefont {Tepper}, \citenamefont {Abbasi},\
  and\ \citenamefont {Netz}}]{Dalton2025}%
  \BibitemOpen
  \bibfield  {author} {\bibinfo {author} {\bibfnamefont {B.~A.}\ \bibnamefont
  {Dalton}}, \bibinfo {author} {\bibfnamefont {A.}~\bibnamefont {Klimek}},
  \bibinfo {author} {\bibfnamefont {H.}~\bibnamefont {Kiefer}}, \bibinfo
  {author} {\bibfnamefont {F.~N.}\ \bibnamefont {Br{\"u}nig}}, \bibinfo
  {author} {\bibfnamefont {H.}~\bibnamefont {Colinet}}, \bibinfo {author}
  {\bibfnamefont {L.}~\bibnamefont {Tepper}}, \bibinfo {author} {\bibfnamefont
  {A.}~\bibnamefont {Abbasi}},\ and\ \bibinfo {author} {\bibfnamefont {R.~R.}\
  \bibnamefont {Netz}},\ }\bibfield  {title} {\bibinfo {title} {{Memory and
  Friction: From the Nanoscale to the Macroscale}},\ }\href
  {https://doi.org/10.1146/annurev-physchem-082423-031037} {\bibfield
  {journal} {\bibinfo  {journal} {Annu. Rev. Phys. Chem.}\ }\textbf {\bibinfo
  {volume} {76}},\ \bibinfo {pages} {431} (\bibinfo {year} {2025})}\BibitemShut
  {NoStop}%
\bibitem [{\citenamefont {Muthukumar}\ \emph {et~al.}(2026)\citenamefont
  {Muthukumar}, \citenamefont {Sundaravadivelu~Devarajan}, \citenamefont
  {Kim},\ and\ \citenamefont {Mittal}}]{Muthukumar2026}%
  \BibitemOpen
  \bibfield  {author} {\bibinfo {author} {\bibfnamefont {K.}~\bibnamefont
  {Muthukumar}}, \bibinfo {author} {\bibfnamefont {D.}~\bibnamefont
  {Sundaravadivelu~Devarajan}}, \bibinfo {author} {\bibfnamefont {Y.~C.}\
  \bibnamefont {Kim}},\ and\ \bibinfo {author} {\bibfnamefont {J.}~\bibnamefont
  {Mittal}},\ }\bibfield  {title} {\bibinfo {title} {{Sticky interactions
  govern sequence-dependent dynamics in biomolecular condensates}},\ }\href
  {https://doi.org/10.1073/pnas.2518384122} {\bibfield  {journal} {\bibinfo
  {journal} {Proc. Natl. Acad. Sci. U.S.A.}\ }\textbf {\bibinfo {volume}
  {123}},\ \bibinfo {pages} {e2518384122} (\bibinfo {year} {2026})}\BibitemShut
  {NoStop}%
\bibitem [{\citenamefont {Leimkuhler}\ and\ \citenamefont
  {Matthews}(2013)}]{Leimkuhler2013}%
  \BibitemOpen
  \bibfield  {author} {\bibinfo {author} {\bibfnamefont {B.}~\bibnamefont
  {Leimkuhler}}\ and\ \bibinfo {author} {\bibfnamefont {C.}~\bibnamefont
  {Matthews}},\ }\bibfield  {title} {\bibinfo {title} {{Rational Construction
  of Stochastic Numerical Methods for Molecular Sampling}},\ }\href
  {https://doi.org/10.1093/amrx/abs010} {\bibfield  {journal} {\bibinfo
  {journal} {Appl. Math. Res. Express}\ }\textbf {\bibinfo {volume} {2013}},\
  \bibinfo {pages} {34} (\bibinfo {year} {2013})}\BibitemShut {NoStop}%
\bibitem [{\citenamefont {Likhtman}\ \emph {et~al.}(2007)\citenamefont
  {Likhtman}, \citenamefont {Sukumaran},\ and\ \citenamefont
  {Ramirez}}]{Likhtman2007}%
  \BibitemOpen
  \bibfield  {author} {\bibinfo {author} {\bibfnamefont {A.~E.}\ \bibnamefont
  {Likhtman}}, \bibinfo {author} {\bibfnamefont {S.~K.}\ \bibnamefont
  {Sukumaran}},\ and\ \bibinfo {author} {\bibfnamefont {J.}~\bibnamefont
  {Ramirez}},\ }\bibfield  {title} {\bibinfo {title} {{Linear Viscoelasticity
  from Molecular Dynamics Simulation of Entangled Polymers}},\ }\href
  {https://doi.org/10.1021/ma070843b} {\bibfield  {journal} {\bibinfo
  {journal} {Macromolecules}\ }\textbf {\bibinfo {volume} {40}},\ \bibinfo
  {pages} {6748} (\bibinfo {year} {2007})}\BibitemShut {NoStop}%
\bibitem [{\citenamefont {Kalathi}\ \emph {et~al.}(2014)\citenamefont
  {Kalathi}, \citenamefont {Kumar}, \citenamefont {Rubinstein},\ and\
  \citenamefont {Grest}}]{Kalathi2014}%
  \BibitemOpen
  \bibfield  {author} {\bibinfo {author} {\bibfnamefont {J.~T.}\ \bibnamefont
  {Kalathi}}, \bibinfo {author} {\bibfnamefont {S.~K.}\ \bibnamefont {Kumar}},
  \bibinfo {author} {\bibfnamefont {M.}~\bibnamefont {Rubinstein}},\ and\
  \bibinfo {author} {\bibfnamefont {G.~S.}\ \bibnamefont {Grest}},\ }\bibfield
  {title} {\bibinfo {title} {{Rouse Mode Analysis of Chain Relaxation in
  Homopolymer Melts}},\ }\href {https://doi.org/10.1021/ma500900b} {\bibfield
  {journal} {\bibinfo  {journal} {Macromolecules}\ }\textbf {\bibinfo {volume}
  {47}},\ \bibinfo {pages} {6925} (\bibinfo {year} {2014})}\BibitemShut
  {NoStop}%
\end{thebibliography}%

\end{document}